# Decision-Tree-Based LFNST Index Prediction Using Boundary-Residual Hypotheses in VVC

Ashi Agarwal[1], Saurabh Puri[3], Chris Joslin[2], Charles Bonnineau[3]

*[1]Systems and Computer Engineering, Carleton University*

*[2]School of Information Technology, Carleton University*

*[3]InterDigital Inc.*

***Abstract*—Low-Frequency Non-Separable Transform (LFNST) is an advanced transform-coding tool in Versatile Video Coding (VVC) that applies a mode-dependent non-separable transform to low-frequency primary-transform coefficients. When LFNST is active, the LFNST index explicitly conveys the selected kernel. This paper investigates whether the active decision between LFNST index 1 and index 2 can instead be inferred from decoder-available signal context. For each candidate index, we generate an inverse-LFNST hypothesis and compare it with the already reconstructed top and left residual boundaries. Boundary mismatch descriptors are combined with coefficient-domain statistics and relative hypothesis features, yielding 191 initial candidates. Feature selection based on decision-tree impurity and permutation importance produces a compact deployment model with 4 signal-derived and 5 metadata features. Experiments using VTM 23.3 under All-Intra Common Test Conditions across Classes A–E and QP 22, 27, 32, and 37 yield approximately 70.32% classification accuracy, with macro F1 around 0.70. Integrated VTM evaluation further achieves an overall luma BD-rate reduction of 0.07%, demonstrating that the decoder-side prediction can translate into a small but measurable coding gain. The results show that the selected boundary and coefficient features contain predictive information.**

***Keywords—****VVC, LFNST, transform signalling, decision tree, decoder-side prediction, residual boundary*

## I. INTRODUCTION

Versatile Video Coding (VVC) improves compression efficiency through a substantially expanded set of coding tools and rate-distortion optimised decisions compared with earlier standards [1], [2]. During encoding, candidate modes are evaluated using a cost that balances distortion and rate, and the selected decisions must subsequently be reproducible at the decoder. Many of these decisions are therefore represented by syntax elements, flags, or indices that contribute to the bitstream rate [3]. Although each syntax element is individually small, frequently signalled tool-selection information remains a relevant target for further coding-efficiency improvement.

Transform coding is one area in which VVC introduces additional decision flexibility. In addition to Multiple Transform Selection (MTS), VVC includes the Low-Frequency Non-Separable Transform (LFNST), which applies a secondary non-separable transform to the low-frequency region of intra-coded transform coefficients [4]. The encoder selects between alternative LFNST kernels through rate-distortion optimisation and explicitly signals the corresponding index using CABAC-based syntax coding [5], [6]. This motivates the question of whether part of the transform-selection information can be inferred from information that is already available at the decoder.

Previous transform-selection research has largely focused on reducing encoder search complexity, for example by pruning transform candidates or using mode-dependent transform decisions [7], [8]. The present work addresses a different objective: predicting the active LFNST kernel at the decoder so that the selected index can potentially be represented more efficiently, as also explored by the authors of [10]. Wang et al. in [10] attempted to achieve coding gain in ECM 19.0 by selecting the best hypothesis from their respective SAD values. Similarly, the proposed method also exploits local residual continuity. For each candidate LFNST index, a decoder-side hypothesis is formed, and its reconstructed boundary is compared with the already available neighbouring residual samples. Coefficient-domain changes induced by the two candidate inverse transforms are also summarised and compared.

The main contributions of this work are fourfold. First, a decoder-compatible hypothesis framework is developed for the binary LFNST index-1 versus index-2 decision. Second, a systematic feature space combining boundary residual comparisons, coefficient magnitude and sparsity statistics, low-frequency concentration measures, and block metadata is evaluated. Third, a compact decision-tree configuration is selected and reproduced in C++ for integration into VTM. Finally, codec-level performance is evaluated against both the standard VTM anchor and a matched implementation of the prior work presented in [10]. The proposed model achieves a reported overall luma BD-rate reduction of 0.07%, while the SAD comparator reaches a gain of 0.05%.

The remainder of this paper is organised as follows. Section II briefly reviews LFNST and defines the prediction target. Section III describes hypothesis generation, feature extraction, feature selection, and model training. Section IV presents the experimental setup. Section V reports classification and feature-importance results and discusses codec integration. Section VI concludes the paper and outlines future work.

## II. LOW-FREQUENCY NON-SEPARABLE TRANSFORM

LFNST is a secondary transform applied to low-frequency coefficients generated by the primary transform for eligible intra-coded blocks. VVC defines mode-dependent LFNST transform sets; for each supported size, four transform sets are available, and each set contains two candidate LFNST kernels. The transform set is derived from the intra prediction mode, whereas the signalled LFNST index determines whether LFNST is disabled or which of the two kernels inside the selected set is used [2], [4].

Accordingly, 0 LFNST index indicates that LFNST is not used, while values 1 and 2 select the first and second kernels, respectively, from the mode-dependent transform set.

This work deliberately isolates the active-kernel decision and therefore treats only samples for which the encoder-selected value is 1 or 2. Index 0 is excluded from the target classes. The prediction problem is consequently binary: given decoder-available neighbouring residual context, block position and geometry, and the two-candidate inverse-LFNST hypotheses, predict whether the encoder selected index 1 or index 2. This separation avoids conflating the decision to enable LFNST with the decision between the two active kernels.

## III. PROPOSED METHODOLOGY

### *A. Boundary and Coefficient Hypotheses*

Each training sample corresponds to an eligible transform block for which the encoder-selected LFNST index is known. Three residual-boundary vectors are stored: the actual reconstructed neighbouring boundary, the boundary reconstructed under the index-1 hypothesis, and the boundary reconstructed under the index-2 hypothesis. The packed representation concatenates the left boundary, stored in reverse order, and the top boundary, yielding a nominal length of $h+w$ for block height $h$ and width $w$. At picture boundaries, only the valid neighbouring residuals are retained, i.e. the top boundary when $x=0$, the left boundary when $y=0$; whereas the top-left block is treated as a protected special case where the boundary-based features are 0.

Three coefficient-domain representations are recorded. The first is the decoded, dequantized coefficient block before any inverse transform is applied. The other two are obtained by applying the candidate inverse-LFNST operations for index 1 and index 2 to this same coefficient block; at this stage, both hypotheses remain in the coefficient domain. Each candidate coefficient block is then passed through the inverse primary transform (DCT-2) to generate the corresponding residual hypothesis. These residual hypotheses are subsequently used for the boundary-continuity comparison with the reconstructed neighbouring residuals.

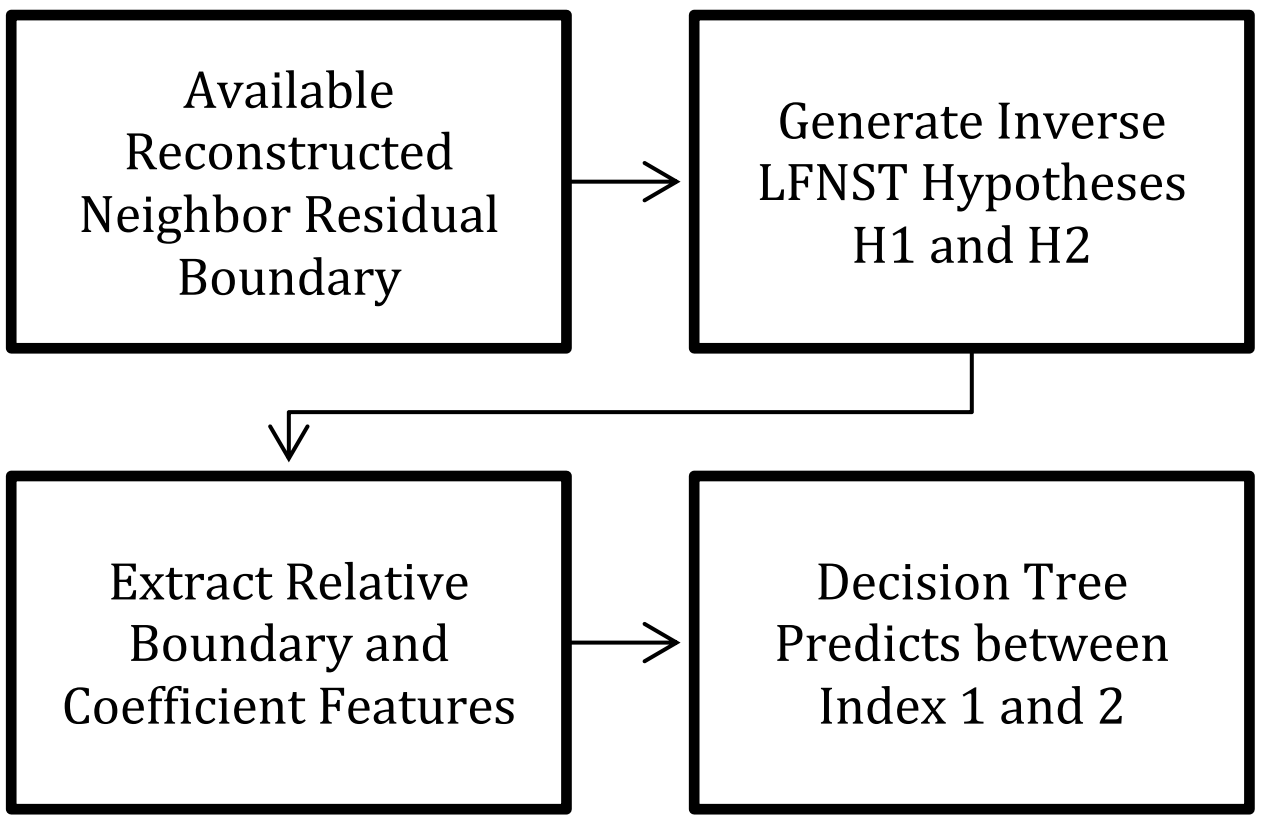

Fig. 1. Decoder-side LFNST index prediction pipeline.

### *B. Feature Extraction*

For each hypothesis boundary, eight descriptors are computed: normalised sum of absolute differences (SAD), gradient correlation, DC value mismatch, difference in mean residual level, variance ratio, lag-one autocorrelation difference, maximum absolute difference, and sign agreement. The underlying assumption is comparative rather than absolute: the correct hypothesis should, on average, be more consistent with the already reconstructed residual context. Accordingly, direct H1-versus-H2 quantities such as boundary-SAD difference and boundary-SAD ratio are explicitly generated.

Coefficient-domain descriptors are computed for the original coefficient field and for both candidate fields. They include sum and mean absolute value, energy, maximum magnitude, variance, standard deviation, number and ratio of non-zero coefficients, L1/L2 ratio, largest-coefficient ratio, low-frequency absolute-value and energy concentration over the first 4, 8, and 16 stored coefficient positions, and last-non-zero support information. Candidate-to-original deltas and ratios are then formed, together with direct H1-versus-H2 deltas and ratios. This systematic expansion produced 191 candidate features before selection.

### *C. Feature Selection and Decision Tree Training*

Repeated feature-ranking and hyperparameter experiments on the complete data are expensive because the corrected dataset contains approximately 4.4 million samples. Feature analysis is therefore performed on sampled datasets of varying sizes, including 50,000, 100,000 and 500,000 sample subsets that preserve coverage of training videos, block sizes, and both target classes. Two complementary feature-importance measures are combined: mean decrease in impurity (MDI) from the trained decision tree and permutation importance on held-out data. Features are ranked by the sum of their MDI and permutation ranks. The same four signal-derived features illustrated in Table II consistently rank among the top four across these sample sizes, although their order varies; these four features are therefore selected for deployment.

Earlier exploratory experiments evaluated using progressively larger prefixes of the combined ranking. The best subset-level accuracy is obtained around 30 features, while using all 191 features slightly reduces performance, indicating substantial redundancy. The final configuration instead retains the four features from Table II and appends x, y, width, height, and QP, resulting in nine inputs. A randomised five-fold cross-validation search is used to tune the decision-tree splitting criterion, depth, minimum samples per split and leaf, and the number of candidate features examined at each split. The final tree is subsequently retrained on the eligible full dataset and converted into deterministic C++ branching logic.

**TABLE II. FINAL SIGNAL-DERIVED FEATURES**

| Rank | Features |
|---|---|
| **1** | Boundary SAD delta (H1-H2) |
| **2** | Boundary SAD ratio (H1/H2) |
| **3** | Coeff. sum-abs delta (H1-H2) |
| **4** | Coeff. L1/L2 ratio-of-ratios |

### *D. Explanation of the Selected Signal-Derived Features*

The four selected signal-derived features are defined using the two candidate LFNST hypotheses. Let $A = \{a_i\}$ denote the available reconstructed residual boundary from neighbouring blocks and $H_1 = \{h_1, i\}$ and $H_2 = \{h_2, i\}$ denote the residual boundaries reconstructed under LFNST indices 1 and 2, respectively. Let $C_1$ and $C_2$ denote the corresponding coefficient blocks after inverse LFNST and before the inverse primary transform. L is the number of valid boundary samples, and ε is a small positive constant used to avoid division by zero.

**1. Boundary SAD delta (H1-H2):**

For each hypothesis, the normalized boundary SAD measures the average absolute mismatch with the already reconstructed neighbouring residual boundary:

$$SAD_j = \frac{1}{L} \sum_i \left| h_{j,i} - a_i \right| , \quad j \in \{1,2\}$$

The selected feature is $F_1 = SAD_1 - SAD_2$. A negative value indicates that hypothesis 1 provides the closer boundary match, whereas a positive value favours hypothesis 2.

**2. Boundary SAD ratio (H1/H2):**

The second feature expresses the relative boundary mismatch of the two hypotheses:

$$F_2 = \frac{SAD_1}{SAD_2 + \varepsilon}$$

Values below one indicate a smaller boundary mismatch for hypothesis 1, while values above one indicate a smaller mismatch for hypothesis 2. Unlike the SAD delta, the ratio normalises the comparison by the magnitude of the competing hypothesis error.

**3. Coefficient sum-absolute delta (H1-H2):**

For each candidate coefficient block, the total coefficient magnitude is computed as:

$$S_{abs}(C_j) = \sum_k |C_j(k)|$$

The feature is $F_3 = S_{abs}(C_1) - S_{abs}(C_2)$. It directly compares the total transform-coefficient magnitude produced by the two inverse-LFNST candidates and therefore indicates their relative coefficient compaction.

**4. Coefficient L1/L2 ratio-of-ratios:**

For each candidate coefficient block, an L1/L2 compactness measure is first computed as:

$$R(C_j) = \frac{\sum_k |C_j(k)|}{\sqrt[2]{\sum_k C_j(k)^2} + \varepsilon}$$

$$F_4 = \frac{R(C_1)}{R(C_2) + \varepsilon}$$

This feature compares the sparsity/compactness characteristics of the two coefficient hypotheses. A smaller L1/L2 value generally corresponds to coefficient energy being concentrated in fewer coefficients; therefore, the ratio describes which candidate produces the more compact coefficient distribution.

Together, the two boundary features capture relative spatial continuity, while the two coefficient-domain features capture relative magnitude and compactness. These signal-derived features are combined with the metadata inputs describing block position, geometry, and quantisation parameter.

## IV. EXPERIMENTAL SETUP

The dataset is generated with VTM 23.3 using the All-Intra configuration and the first frame of the Common Test Conditions (CTC) sequences from Classes A–E. QP values 22, 27, 32, and 37 are tested. Eligible samples are retained only when the selected LFNST index is 1 or 2 matching the filtering condition used during training and codec integration. The resulting corrected dataset contains approximately 4.4 million samples.

**TABLE III. EXPERIMENTAL CONFIGURATION**

| Item | Configuration |
| --- | --- |
| Reference software | VTM 23.3 |
| Coding configuration | All-Intra |
| QP values | 22, 27, 32, 37 |
| Sequences | CTC Classes A–E |
| Frames | First frame per sequence/QP |
| Target classes | LFNST index 1 vs. 2 |
| Dataset size | ≈ 4.4 million samples |
| Final input | 4 best signal features + x,y,w,h, QP |

To improve robustness, the dataset is partitioned by source video and QP, such that all transform blocks from the same video–QP combination are assigned to a single training, validation, or test partition. This prevents highly correlated blocks from the same encoding configuration from appearing across multiple partitions and inflating apparent generalisation. Class weighting is applied during training to reduce bias toward the more frequent active index.

For a matched state-of-the-art comparison, the previously presented SAD-based LFNST-index predictor [10] was ported into the same VTM codebase and evaluated with the same sequences, QPs, and coding configuration. Re-evaluating the comparator in VTM avoids attributing differences to the original ECM anchor rather than to the prediction method itself.

## V. RESULTS AND DISCUSSION

### *A. Feature Selection Across Sample Sizes*

**TABLE IV. FEATURE-COUNT ACCURACY FOR 50K SAMPLES**

| Number of Features | Accuracy |
| --- | --- |
| 5 | 69.04% |
| 10 | 69.06% |
| 30 | 70.17% |
| 191 | 68.23% |

Table IV summarises the feature-count experiment on one of the representative training data subset. Accuracy improves from roughly 69% with small-ranked feature sets to 70.17% with 30 features but falls to 68.23% when all 191 mechanically expanded features are used, suggesting redundancy in the expanded feature set. The final model uses four signal-derived features selected for their consistent top-four ranking across sampled datasets of 50,000, 100,000, and 500,000 samples, together with five metadata features. Its holdout performance is reported separately below.

### *B. Final Model Performance*

The final nine-input deployment model, comprising four signal-derived features and five metadata features, achieves

70.32% holdout accuracy on the test samples. Recall is 72.75% for index 1 and 67.48% for index 2, with corresponding precisions of approximately 72% and 68%. The macro F1-score is approximately 0.70. The normalised confusion matrix shows misclassification rates of 27.25% and 32.52% for index 1 and index 2, respectively.

**TABLE V. FINAL HOLDOUT PERFORMANCE**

| Metric | Result |
| --- | --- |
| Accuracy | 70.32% |
| Precision idx 1 | ≈72% |
| Recall idx 1 | 72.75% |
| Precision idx 2 | ≈68% |
| Recall idx 2 | 67.48% |
| Macro F1 | ≈0.70 |

**TABLE VI. NORMALIZED CONFUSION MATRIX**

| Actual | Pred. 1 | Pred. 2 |
| --- | --- | --- |
| Index 1 | 72.75% | 27.25% |
| Index 2 | 32.52% | 67.48% |

## *C. Feature Importance*

Both MDI and permutation importance identify the relative boundary SAD measures as the strongest predictors. The H1-versus-H2 boundary-SAD delta alone accounts for an MDI importance of 0.2508 and produces the largest held-out accuracy reduction under permutation on one of the representative subsets. Coefficient-sum-absolute difference is the strongest transform-domain descriptor, followed by L1/L2-ratio comparisons. Feature-ranking experiments identify the same four signal-derived features among the top four across sampled datasets of 50,000, 100,000, and 500,000 samples. Their relative order changes with sample size, so no single fixed ranking is assigned to the selected set. This consistency motivates retaining these four features alongside the five metadata inputs.

**TABLE VII. REPRESENTATIVE FEATURE IMPORTANCE FOR 50K SAMPLES**

| Feature | MDI | Perm. |
| --- | --- | --- |
| Boundary SAD delta | 0.2508 | 0.0664 |
| Coeff. sum-abs delta | 0.1959 | 0.0290 |
| Boundary SAD ratio | 0.1120 | 0.0344 |
| Coeff. L1/L2 ratio-of-ratios | 0.0382 | 0.0080 |
| Coeff. L1/L2 delta | 0.0297 | 0.0104 |
| Coeff. mean-abs ratio | 0.0181 | 0.0083 |

## *D. Codec Integration and Rate-Distortion Performance*

The trained decision tree is translated to C++ and inserted immediately before the inverse-transform stage at the point where both candidate inverse-LFNST hypotheses can be reconstructed. The implementation reproduces packed-boundary indexing, coefficient statistics, ratio definitions, and feature order exactly.

The integrated signalling experiment codes whether the decoder-side prediction is correct rather than directly coding the two-valued active index. If the prediction is wrong, the decoder selects the opposite active index as depicted in [10]. A dedicated CABAC context is used for the prediction-error flag. In the integrated VTM evaluation, this design achieves an average luma BD-rate reduction of 0.07% relative to the corresponding anchor. Detailed class-level results are reported in Table VIII.

**TABLE VIII. INTEGRATED VTM BD-RATE RESULTS**

| Class | BD-rate Y (%) | BD-rate U (%) | BD-rate V (%) |
| --- | --- | --- | --- |
| **Class A1** | -0.15% | 0.15% | 0.50% |
| **ClassA2** | -0.06% | 0.80% | -0.17% |
| **Class B** | -0.04% | 0.04% | 0.03% |
| **Class C** | 0.01% | 0.20% | 0.25% |
| **Class E** | -0.13% | 0.22% | 0.09% |
| **Overall** | -0.07% | 0.25% | 0.13% |
| **Class D** | 0.13% | -0.78% | -1.22% |

Accuracy also varies across sequences and QPs, with some sequence-QP combinations remaining close to chance and others exceeding 70%. This content dependence indicates that local boundary continuity and coefficient compaction only partially approximate the encoder RDO decision, which also depends on quantisation, coefficient coding, syntax rate, and interactions with other coding tools. In addition, the current low-frequency prefix descriptors use stored coefficient order; aligning these measurements with the exact VVC scan order is a further refinement.

## *E. Comparison with Prior SAD-Based LFNST Index Prediction*

To determine whether the additional decision-tree features translate into a codec-level advantage, the prior SAD-based hypothesis selector [10] was evaluated in the matched VTM setup. The comparator uses the same general decoder-side hypothesis concept but chooses the candidate with the lower boundary SAD, without a learned model. Its class-wise rate-distortion results are shown in Table IX.

**TABLE IX. MATCHED VTM RESULTS FOR PRIOR SAD-BASED PREDICTOR [10]**

| Class | BD-rate Y (%) | BD-rate U (%) | BD-rate V (%) |
| --- | --- | --- | --- |
| **Class A1** | -0.14 | -0.04 | -0.33 |
| **ClassA2** | -0.07 | 1.10 | -0.09 |
| **Class B** | -0.04 | -0.02 | 0.25 |
| **Class C** | 0.06 | 0.22 | -0.01 |
| **Class E** | -0.11 | -0.11 | -1.12 |
| **Overall** | -0.05 | 0.20 | -0.19 |
| **Class D** | -0.12 | -0.81 | -0.36 |

Table X summarizes the reported overall results. The proposed model records a luma BD-rate change of -0.07%, compared with -0.05% for the SAD-only method. For both methods, the reported overall average excludes Class D, in accordance with the JVET-J1010 Common Test Conditions. Across Classes A1, A2, B, C, D, and E, the proposed luma changes span -0.15% to +0.13%, compared with -0.14% to +0.06% for the SAD predictor, indicating a wider observed range for the proposed model. The result is also important because it separates classification performance from compression performance: a richer predictor may explain more of the encoder decision without necessarily producing a more favourable distribution for entropy coding of the prediction error flag.

**TABLE X. STATE-OF-THE-ART COMPARISON**

| Method | Y (%) | U (%) | V (%) |
| --- | --- | --- | --- |
| SAD [10] | -0.05 | 0.20 | -0.19 |
| Proposed DT | -0.07 | 0.25 | 0.13 |

## VI. CONCLUSION AND FUTURE WORK

This paper investigated decoder-side prediction of the active LFNST index in VVC using boundary-residual hypotheses and coefficient-domain evidence. The corrected pipeline generates two candidate inverse-LFNST hypotheses, compares each with the available neighbouring residual boundary, and augments those comparisons with transform-domain magnitude, sparsity, support, and low-frequency concentration statistics. A systematic expansion produced 191 candidate features, from which four signal-derived features were selected using impurity and permutation importance. These features consistently ranked among the top four across sampled datasets of 50,000, 100,000, and 500,000 samples, although their order varied. Combined with five metadata features, they form a nine-input decision-tree model.

The final model achieved approximately 70.32% holdout accuracy with a macro F1-score near 0.70. Relative boundary SAD was the most informative feature, while coefficient-sum-absolute and L1/L2-ratio differences provided complementary evidence. The close agreement between the offline implementation and the C++ codec implementation confirms that the selected features can be reproduced deterministically inside VTM. More importantly, the integrated signalling experiment produced an overall luma BD-rate reduction of 0.07%, showing that the proposed decoder-side inference can deliver a measurable compression benefit despite the moderate classification accuracy.

The matched comparison with the prior SAD-only hypothesis selector provides an important qualification of this result. The SAD method achieves a -0.05% overall luma BD-rate change. Although the proposed model reports a larger luma reduction, its chroma increases prevent a broad claim of superior codec performance. Future work should focus on tree pruning, efficient feature computation, confidence-gated hybrid prediction in which the decision tree is invoked only for SAD-ambiguous blocks, and training objectives that more directly optimise prediction-error entropy or rate-distortion impact rather than classification accuracy alone.

## ACKNOWLEDGMENT

The authors gratefully acknowledge the financial support and technical guidance provided by InterDigital Inc. during this research.

## REFERENCES

[1] B. Bross, J. Chen, J.-R. Ohm, G. J. Sullivan, and Y.-K. Wang, “Developments in International Video Coding Standardization After AVC, With an Overview of Versatile Video Coding (VVC),” Proc. IEEE, vol. 109, no. 9, pp. 1463–1493, Sep. 2021, doi: 10.1109/JPROC.2020.3043399.

[2] B. Bross et al., “Overview of the Versatile Video Coding (VVC) Standard and its Applications,” IEEE Trans. Circuits Syst. Video Technol., vol. 31, no. 10, pp. 3736–3764, Oct. 2021, doi: 10.1109/TCSVT.2021.3101953.

[3] A. Ortega and K. Ramchandran, “Rate-distortion methods for image and video compression,” IEEE Signal Process. Mag., vol. 15, no. 6, pp. 23–50, Nov. 1998, doi: 10.1109/79.733495.

[4] X. Zhao et al., “Transform Coding in the VVC Standard,” IEEE Trans. Circuits Syst. Video Technol., vol. 31, no. 10, pp. 3878–3890, Oct. 2021, doi: 10.1109/TCSVT.2021.3087706.

[5] F. Auli-Llinàs, “Context-Adaptive Binary Arithmetic Coding With Fixed-Length Codewords,” IEEE Trans. Multimedia, vol. 17, no. 8, pp. 1385–1390, Aug. 2015, doi: 10.1109/TMM.2015.2444797.

[6] D. Karwowski and M. Domański, “Context-adaptive binary arithmetic coding with precise probability estimation and complexity scalability for high-efficiency video coding,” J. Electron. Imaging, vol. 25, no. 1, p. 013010, Jan. 2016, doi: 10.1117/1.JEI.25.1.013010.

[7] T. Fu, H. Zhang, F. Mu, and H. Chen, “Two-Stage Fast Multiple Transform Selection Algorithm for VVC Intra Coding,” in Proc. IEEE Int. Conf. Multimedia Expo (ICME), Shanghai, China, 2019, pp. 61–66, doi: 10.1109/ICME.2019.00019.

[8] C. Bonnineau, S. Puri, K. Naser, T. Poirier, and F. Le Léannec, “Low-Complexity Transform Design Using Hybrid Intra MTS,” in 2024 Picture Coding Symposium (PCS), 2024, pp. 1–5, doi: 10.1109/PCS60826.2024.10566353.

[9] JVET, “Common Test Conditions and Software Reference Configurations,” Joint Video Experts Team, document JVET-J1010, 2018.

[10] JVET, “Non-EE2: Intra LfnstIdx Prediction,” Joint Video Experts Team, document JVET-AO0218, 2026.